\documentclass[letterpaper,twocolumn,10pt]{article}
\usepackage{usenix2019_v3}

\usepackage{tikz}
\usepackage{amsmath}

\usepackage{filecontents}
\usepackage{xcolor}
\usepackage{lmodern}                       
\usepackage[skins,breakable]{tcolorbox}
\usepackage{statebox}                      
\definecolor{codebg}{HTML}{F7F7F5}
\usepackage{booktabs,tabularx}
\usepackage{multirow}

\newcommand{\sys}{MemStretch}
\newcommand{\sched}{ReadyFirst}
\newcommand{\alloc}{FlexPush}
\newcommand{\xfer}{RailGather}

\definecolor{insightBg}{HTML}{F2F8F7}
\definecolor{insightBar}{HTML}{147A76}
\newcounter{paperinsight}

\newcommand{\insight}[1]{%
  \refstepcounter{paperinsight}%
  \begin{tcolorbox}[
    colback=insightBg,
    colframe=insightBar,
    boxrule=0.45pt,
    leftrule=2.4pt,
    arc=1.5pt,
    left=5.5pt, right=5.5pt, top=2.5pt, bottom=2.5pt,
    before skip=7pt plus 2pt minus 1pt, after skip=8pt plus 2pt minus 1pt
  ]
  \noindent\underline{\textbf{\textit{Insight \thepaperinsight:}}}\enspace #1
  \end{tcolorbox}%
}
\begin{document}

\date{}

\title{\Large \bf Who Moved My Decode Memory? \\
Recovering Lost KV Cache in Disaggregated LLM Serving
}

\author{
{\rm Qize Yang$^{1}$, Siran Liu$^{2}$, Donghua Jiang$^{2}$, Chuwen Zhang$^{2}$, Theo Tang$^{2}$, Guancheng Du$^{2}$,}\\[0.25em]
{\rm Wei Liu$^{2,\ast}$, Kai Liu$^{2}$, Jianchen Zhu$^{2}$, Yang Hu$^{1,\ast}$, Shouyi Yin$^{1}$}\\[0.55em]
{\it $^{1}$Tsinghua University \qquad $^{2}$Tencent}\\[0.35em]
{\normalsize\rm\texttt{reedlauliu@tencent.com}, \texttt{hu\_yang@tsinghua.edu.cn}}
} 

\maketitle
\begingroup
\renewcommand\thefootnote{\ensuremath{\ast}}%
\footnotetext{Corresponding authors.}%
\endgroup

\begin{abstract}
In prefill-decode disaggregated LLM serving, decode-side KV memory limits batch size and throughput, particularly for agentic workloads. During the prefill-to-decode handoff, this capacity is wasted both before and after allocation. Before allocation, first-in-first-out (FIFO) admission blocks subsequent requests whenever the queue head exceeds available memory, leaving free blocks idle. After allocation, early reservations occupy decode blocks throughout prefill and KV transfer without supporting token generation.

Therefore, we present \sys{}, a disaggregated serving system that minimizes non-decoding memory loss across three coordinated handoff decisions. \sched{} uses readiness-aware backfilling to prioritize requests ready to decode while protecting skipped requests from repeated bypassing. To reduce pre-decode occupancy, \alloc{} defers allocation based on prefill progress while preserving opportunities to overlap KV delivery with computation. Under asymmetric parallelism, \xfer{} distributes KV traffic across decode-side network interfaces and overlaps RDMA KV transfer with NVLink gathering through bounded relay buffers. We implement \sys{} in vLLM. On production and public traces across four models, \sys{} reduces wasted decode KV capacity by 69\% on average relative to vLLM-Push. This reclaimed capacity increases average request throughput by 29.2\% and reduces mean TTFT by 30.8\%.
\end{abstract}

\section{Introduction}

\begin{figure}[t]
    \centering
    \includegraphics[width=1\linewidth]{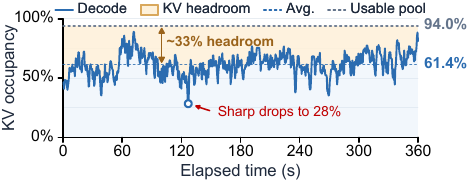}
    \vspace{-7mm}
    \caption{Underutilized decode KV memory in PD-disaggregated LLM serving.}
    \label{fig:intro}
\end{figure}

\begin{figure*}[t]
    \centering
    \includegraphics[width=1\linewidth]{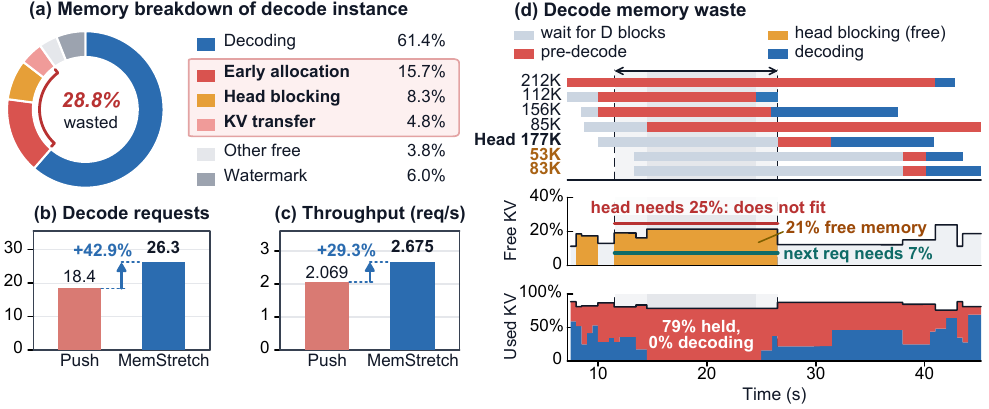}
    \vspace{-9mm}
    \caption{Decode KV capacity loss in disaggregated serving. (a) Breakdown of the decode memory. Reclaiming this capacity in \sys{} increases active decode requests by 42.9\% in (b) and request throughput by 29.3\% in (c). (d) Timeline of decode memory waste on a single decode rank.}
    \label{fig:moti}
\end{figure*}

Prefill-decode (PD) disaggregation separates compute-bound prompt processing from memory-bandwidth-bound token generation across GPU instances, enabling each phase to scale independently with its own parallelism strategy~\cite{distserve,splitwise,mooncake,chen2024kvdirect,jin2024pdserve,hu2024tetriinfer}. Because decode instances depend on large batch sizes to saturate memory bandwidth, decode key-value (KV) cache capacity directly limits serving throughput. However, disaggregation requires transferring each request's prompt KV cache from a prefill instance (P) to a decode instance (D) before generation starts. Prior work on disaggregated serving largely overlooks how this handoff reduces usable decode KV capacity~\cite{distserve,splitwise,li2025flowkv,wu2025arrow}. As Fig.~\ref{fig:intro} illustrates on a production agentic workload, a decode KV pool devotes only 61.4\% of its capacity to active decoding on average, with frequent sharp drops to about 28\%.

Through a detailed characterization of decode KV pool utilization, we identify two forms of decode capacity loss during PD handoff. The first is \emph{admission-induced idling}, where free blocks sit unused because the admission order prevents later requests that would fit from being admitted. Under first-in-first-out (FIFO) admission, a head request that exceeds available free memory stalls the requests behind it, leaving free blocks idle.

The second is \emph{pre-decode occupancy}, where destination blocks are already allocated on D while the request is still waiting for prefill or KV transfer. This waste depends on both allocation timing and KV delivery duration. Early allocation, as in vLLM-Push~\cite{vllmNixlPush}, reserves destination blocks and exposes their addresses upon arrival so KV transfer can overlap with prefill. However, those blocks remain tied up throughout prefill queuing and computation. Conversely, late allocation, as in vLLM-Pull~\cite{vllmNixlPull,chen2024kvdirect}, avoids holding decode blocks during prefill by allocating only after prefill finishes, but places the entire KV transfer on the inference critical path.

Even with well-timed allocation, destination blocks remain occupied throughout KV delivery. Prefill and decode instances often adopt asymmetric parallelism, such as tensor parallelism on P and data parallelism on D. As a result, a single decode GPU receives KV shards from multiple prefill ranks through its local NIC. This $N$-to-1 incast slows KV delivery while other NICs on the decode node remain idle, extending transfer-time occupancy.

These observations motivate \sys{}, a disaggregated serving system that coordinates request admission, block allocation, and KV transfer. Its central idea is to commit decode memory in step with each request's readiness to start decoding. To reduce admission-induced idling, \sched{} scans past blocked queue heads that exceed available memory, allowing subsequent ready requests to fill free blocks. To prevent starvation of large requests, \sched{} tracks the total block volume admitted ahead of each skipped request and halts further bypassing once that volume exceeds the skipped request's own demand.

To reduce pre-decode occupancy during prefill, \alloc{} schedules decode block allocation according to prefill progress, aiming to allocate as late as possible while still overlapping KV transfer with computation. Newly arrived requests wait on D with zero blocks allocated. On P, \alloc{} tracks prefill progress, predicts remaining computation time, and estimates KV transfer latency, triggering decode-side allocation only when remaining prefill time approaches the transfer time. This substantially reduces occupancy during prefill queuing and early computation while preserving compute-transfer overlap in the final prefill steps.

Once destination blocks are allocated, \xfer{} shortens KV delivery under asymmetric parallelism by avoiding single-NIC incast. \xfer{} spreads incoming shards across multiple NICs on the decode node using peer decode GPUs as relays, then gathers the shards to the owner GPU over NVLink. By pipelining inter-node RDMA writes with intra-node NVLink gathers through small ping-pong staging buffers, \xfer{} keeps relay memory overhead low while sharply cutting transfer duration and overall transfer-time memory occupancy.

We implement \sys{} in vLLM~\cite{kwon2023vllm} and evaluate it on production and public agentic traces~\cite{semianalysis_weka2026}. Across all workloads, \sys{} outperforms both vLLM-Push and vLLM-Pull in throughput and mean time to first token (TTFT) while keeping median time per output token (TPOT) nearly unchanged. Relative to vLLM-Push, it raises active decode KV share by 13\%, cuts wasted KV capacity by 69\%, improves throughput by 29.2\%, and lowers mean TTFT by 30.8\% on average, with peak gains of 57\% and 52\%.

This paper makes three contributions:
\begin{itemize}
    \setlength{\itemsep}{1pt}\setlength{\parskip}{0pt}\setlength{\parsep}{0pt}
    \item \textbf{Problem characterization:} We quantify admission-induced idling and pre-decode occupancy during PD handoff, which together waste 28.8\% of decode KV capacity on a production trace, tracing them to head blocking, early allocation, and $N$-to-1 KV incast.
    \item \textbf{System design:} We design \sys{} to address all three causes of capacity loss via \sched{} for non-blocking admission with starvation protection, \alloc{} for progress-driven predictive allocation, and \xfer{} for pipelined multi-rail KV transfer.
    \item \textbf{Implementation and evaluation:} We build \sys{} in vLLM and evaluate it on production and public agentic traces, reducing wasted decode KV share by 69\%, improving throughput by 29.2\%, and lowering mean TTFT by 30.8\% on average over vLLM-Push.
\end{itemize}

\section{Background \& Motivation}
\label{backmoti}

\subsection{Prefill-Decode Disaggregation}

Prefill-decode disaggregation separates prompt processing and token generation onto dedicated prefill and decode instances~\cite{distserve,splitwise,hu2024memserve,hu2024tetriinfer}. After finishing prefill, P transfers the request's KV cache to D to generate output tokens. Separating the two phases allows each to choose its own parallelism strategy and scaling ratio. For example, P often uses tensor parallelism (TP) to accelerate compute-bound prompt processing across GPUs, while D uses data parallelism (DP) to place separate requests on different ranks and increase serving concurrency.

Decode throughput scales with batch size, which is bounded by available decode GPU memory. After accounting for model weights, runtime activations, and the allocation watermark, the remaining HBM forms a shared paged KV pool~\cite{kwon2023vllm}. Its usable capacity determines how many requests can decode concurrently on each rank, especially under long-context and multi-turn agentic workloads~\cite{wu2024loongserve,lin2024parrot,gao2024cachedattention,yu2025pensieve,luo2025autellix}. Although PD disaggregation enables each phase to specialize, cross-instance KV handoff makes this decode KV pool much harder to utilize efficiently.

\subsection{Decode KV Capacity Loss}

Fig.~\ref{fig:moti}(a) breaks down how the decode KV pool is used under vLLM-Push on a Qwen3-30B-A3B production trace~\cite{vllmNixlPush}. Only 61.4\% of the pool actively supports token generation. Aside from the 6.0\% allocation watermark and 3.8\% in small unallocatable fragments, 28.8\% of total decode KV capacity is lost during the handoff: 8.3\% sits idle due to head blocking, 15.7\% is tied up by early allocation during prefill queuing and computation, and 4.8\% is held while waiting for KV transfer to finish. This loss directly reduces serving throughput. As Fig.~\ref{fig:moti}(b) and Fig.~\ref{fig:moti}(c) show on the same workload, reclaiming these losses in \sys{} increases average active decode concurrency by 42.9\%, from 18.4 to 26.3 requests, and raises request throughput by 29.3\%, from 2.069 to 2.675\,req/s.

\begin{figure*}[t]
    \centering
    \includegraphics[width=1\linewidth]{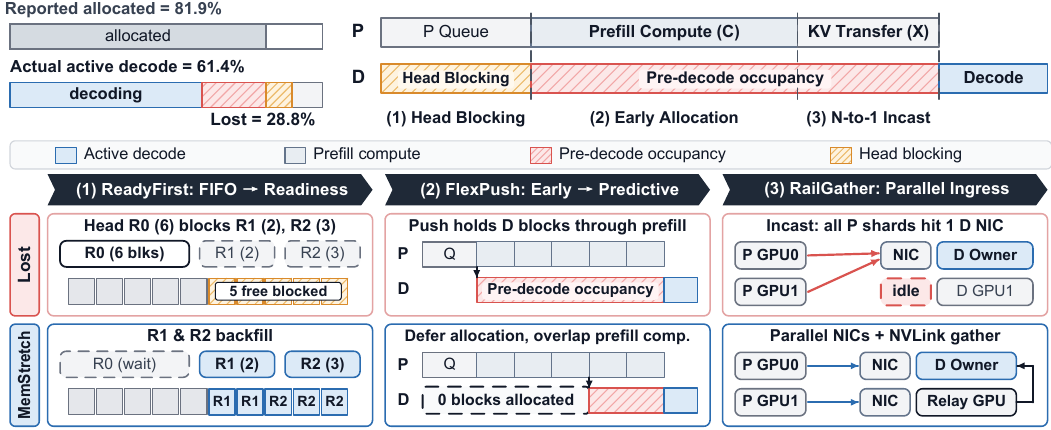}
    \vspace{-7mm}
    \caption{Overview of \sys{}, which recovers decode KV capacity lost during PD handoff through \sched{} admission, \alloc{} allocation timing, and \xfer{} multi-rail transfer.}
    \label{fig:overview}
\end{figure*}

\noindent
\textbf{Admission-Induced Idling.}
The decode admission policy governs how competing requests share finite HBM on each decode rank. Existing disaggregated connectors scan waiting requests in strict FIFO arrival order and allocate all blocks a request needs before receiving its KV cache~\cite{vllmNixlPush,vllmNixlPull}. When the head request does not fit, the scheduler stops scanning immediately. Fig.~\ref{fig:moti}(d) zooms into one decode rank during a blocking interval. The 177K-token head request requires 25\% of the KV pool, whereas only 21\% is free. Allocation for the head fails and stalls the 53K-token request behind it, which needs only 7\%. Throughout this interval, 21\% of the pool remains idle despite waiting requests that fit. Admitting smaller requests that fit ahead of a blocked head reclaims these idle blocks immediately~\cite{lifka1995anl,mualem2001easy}, but unrestricted bypassing risks starving large requests~\cite{sheng2024fairness}.

\noindent
\textbf{Pre-Decode Occupancy.}
Even allocated blocks do not always serve token generation. In disaggregated serving using vLLM-Push, D has to hold destination KV blocks for requests still queued for prefill, running prefill, or receiving KV. We define \emph{pre-decode occupancy} as the share of the KV pool held by requests that have not yet started decoding. In the bottom panel of Fig.~\ref{fig:moti}(d), pre-decode allocations occupy 79\% of the pool during the blocking interval while active decoding falls to 0\%, despite high overall KV-pool utilization. Fig.~\ref{fig:moti}(a) shows that pre-decode occupancy averages 20.5\% of the pool, with 15.7\% from early allocation and 4.8\% from KV delivery.

\noindent
\textbf{Allocation Timing.}
In vLLM-Push~\cite{vllmNixlPush}, D reserves destination blocks as soon as a request passes admission, even while the request is still queued or running prefill on P, which causes the 15.7\% early-allocation loss in Fig.~\ref{fig:moti}(a). vLLM-Pull avoids prefill-time occupancy by deferring decode allocation until prefill finishes~\cite{vllmNixlPull,chen2024kvdirect}. However, waiting until completion places both block allocation and the entire KV transfer on the inference critical path, forfeiting overlap between prefill computation and KV transfer~\cite{strati2024d}. Moreover, P must keep the source KV cache pinned until D finishes pulling it, reducing prefill concurrency and lengthening prefill queuing. Achieving both low pre-decode occupancy and low TTFT therefore requires allocating decode blocks in step with prefill progress.

\noindent
\textbf{KV Delivery.}
Because PD disaggregation allows prefill and decode instances to adopt asymmetric parallelism, KV delivery often suffers from $N$-to-1 RDMA incast~\cite{zhu2015congestion,mittal2015timely,li2019hpcc,ren2025enabling}. For example, when P runs with $\mathrm{TP}=8$ and D runs with $\mathrm{DP}=8$, a request's KV cache is sharded across eight prefill GPUs but lands on a single decode GPU. All eight shards converge onto the single NIC attached to that decode GPU, while the node's other seven NICs sit idle for that transfer~\cite{ren2026tent}. This single-NIC bottleneck prolongs KV delivery and keeps destination blocks occupied before decoding begins.

\insight{High KV-pool occupancy may mask low decode utilization. Head blocking, early reservation, and transfer-time occupancy are the main causes.}
\section{\sys{} Design}
\label{design}

\subsection{Overview}

\sys{} is a disaggregated LLM serving system that maximizes active decode KV capacity by reducing handoff-caused memory waste. As Sec.~\ref{backmoti} shows, decode capacity is lost to head blocking and pre-decode occupancy. Fig.~\ref{fig:overview} shows the execution process of \sys{}. When the router pairs a request with a prefill instance and a decode instance, D places the request in \stWaitAlloc with zero KV blocks allocated. \sys{} then coordinates three mechanisms across the handoff lifecycle so decode blocks transition cleanly from free capacity to brief pre-decode occupancy, and then to active decoding.

\noindent
\textbf{\sched{} admission.}
\sched{} gives priority to requests expected to finish prefill and KV transfer soonest. If the next request needs more KV blocks than are available, the scheduler skips it and considers the next one that fits. Once the blocks admitted ahead of a skipped request exceed its own demand, the scheduler stops admitting new requests on that decode rank so that freed blocks can accumulate for it.

\noindent
\textbf{\alloc{} predictive allocation.}
As Sec.~\ref{allocation} describes, newly arrived requests hold zero blocks while waiting in \stWaitAlloc on D. By tracking prefill progress on P and comparing remaining computation time against control RTT and expected KV transfer time, \alloc{} triggers decode-side allocation just in time to overlap KV streaming with prefill computation.

\noindent
\textbf{\xfer{} multi-rail transfer.}
Once destination blocks are allocated, \xfer{}, presented in Sec.~\ref{transfer}, borrows NICs on peer decode GPUs acting as relays to turn an $N$-to-1 RDMA incast into $N$ parallel 1-to-1 transfers, followed by an intra-node NVLink gather to the owner GPU. A two-slot ping-pong buffer overlaps RDMA writes with NVLink gathers while bounding relay staging memory.

\subsection{\sched{}: Readiness-Aware Admission}
\label{schedule}

Standard disaggregated admission scans waiting requests in FIFO arrival order and stops scanning as soon as the head request does not fit. Later requests that fit in the available free blocks remain stalled, leaving usable decode memory idle until the next scheduling step. This idle memory shrinks decode batch size, lowers throughput, and inflates TTFT for blocked requests.

Skipping a blocked queue head puts free blocks to work immediately~\cite{lifka1995anl,mualem2001easy}, but unrestricted bypassing risks starving large requests~\cite{sheng2024fairness}. Because admitted requests hold their blocks until decoding finishes, a steady stream of short requests repeatedly consumes newly freed blocks while a large request waits indefinitely. Starving large requests degrades tail TTFT and keeps their source KV caches pinned on P, reducing prefill concurrency. Out-of-order admission therefore requires an explicit protection rule.

\begin{figure}[t]
    \centering
    \includegraphics[width=\linewidth]{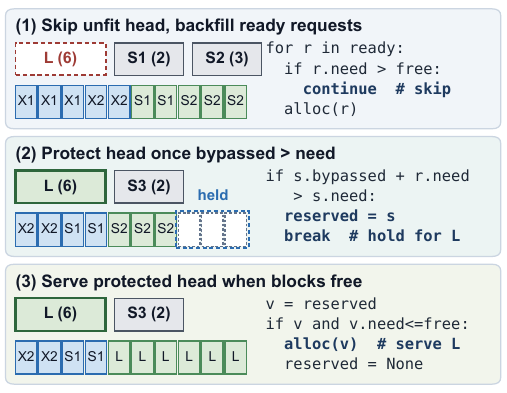}
    \vspace{-5mm}
    \caption{\sched{} scheduling. (1) Ready requests that fit bypass \texttt{L}. (2) When bypassed blocks exceed the bound, \sched{} reserves free blocks for \texttt{L}. (3) Once enough blocks free up, \sched{} admits \texttt{L} first.}
    \label{fig:sche}
\end{figure}

Fig.~\ref{fig:sche} illustrates the \sched{} admission procedure on a single decode DP rank. For each waiting request that has not yet been allocated blocks, \sched{} estimates its readiness time as its remaining prefill time on P plus its expected KV transfer time, and sorts candidates by earliest readiness, breaking ties by arrival time. Blocks thus go first to requests closest to starting decode. When a candidate does not fit in free memory, \sched{} records it as skipped and continues scanning rather than aborting the round as FIFO does, preventing a single large request from stalling the queue.

To protect skipped requests from starvation, \sched{} tracks for each skipped request $s$ the cumulative number of KV blocks granted to requests admitted ahead of it, denoted $s.\text{bypassed}$. Before admitting a later request $r$ that fits, \sched{} checks whether admitting $r$ would push any skipped request's bypassed block count above its own demand $s.\text{need}$. If so, \sched{} stops scanning, marks the first such request $s$ as the protected target, and forbids further bypassing until $s$ is admitted or leaves. Protection does not pre-allocate blocks. It simply holds newly freed capacity for $s$ while allowing active decode requests to keep appending output tokens. Counting bypassed blocks rather than request counts ensures that one large bypass is weighted properly against several small ones. Each DP rank protects at most one request at a time.

Bounding bypassed volume by $s.\text{need}$ scales protection directly with each request's memory footprint without requiring workload-specific tuning. Sec.~\ref{evaluation} evaluates the resulting throughput gains and per-length TTFT distributions, showing that \sched{} speeds up short and medium requests without starving long ones.

\subsection{\alloc{}: Progress-Driven Allocation Timing}
\label{allocation}

Decode block allocation reserves HBM for incoming KV writes. Let a request's KV cache size be $M$, its decode allocation time be $t_{\mathrm{alloc}}$, and its decode start time be $t_{\mathrm{decode}}$. Pre-decode occupancy then equals $M \times (t_{\mathrm{decode}} - t_{\mathrm{alloc}})$. Minimizing this waste requires placing $t_{\mathrm{alloc}}$ as close to $t_{\mathrm{decode}}$ as KV delivery allows.

\begin{figure}[t]
    \centering
    \includegraphics[width=\linewidth]{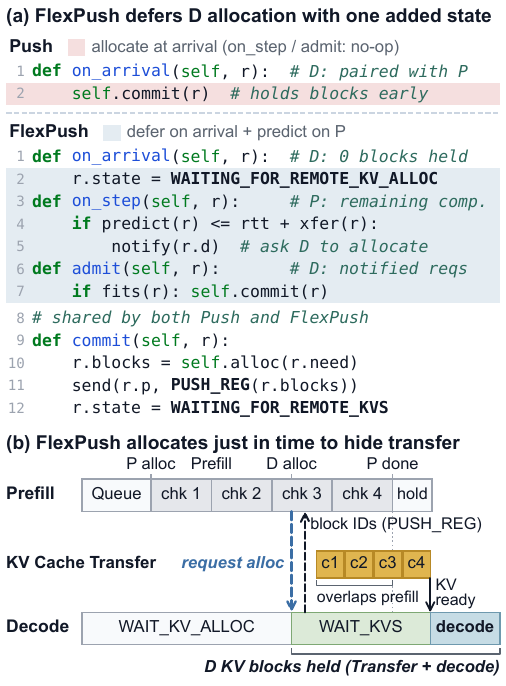}
    \vspace{-5mm}
    \caption{\alloc{} workflows. (a) \alloc{} adds \stWaitAlloc to defer decode block commitment until P signals readiness. (b) Prefill overlaps KV transfer.}
    \label{fig:flexpush}
\end{figure}

Fig.~\ref{fig:flexpush}(a) compares vLLM-Push with \alloc{}. vLLM-Push allocates destination blocks upon request arrival, even while the request is still queued on P, and holds those blocks idle throughout prefill queuing and execution. Deferring allocation until P is ready to send KV upon prefill completion eliminates prefill-time occupancy, leaving only the transfer window. \alloc{} goes one step further by predicting when prefill will finish and triggering allocation one transfer window earlier. Because P begins streaming already-computed KV chunks as soon as D returns destination block IDs~\cite{strati2024d,vllmNixlPush}, transfer overlaps with the remaining prefill computation. Pre-decode occupancy stays close to a single transfer duration, while TTFT avoids the full transfer delay and exposes only the tail of the final prefill chunk.

To decouple arrival from memory commitment, \alloc{} introduces the \stWaitAlloc state on D. Arriving requests enter this state with zero decode blocks held. Once P begins prefill, it tracks progress and sends an allocation request to D when remaining prefill time approaches the required lead time. Only after D allocates blocks and returns their IDs does the request transition to \stWaitKVS and begin receiving KV data. As Fig.~\ref{fig:flexpush}(b) shows, P writes already-computed KV chunks immediately and streams subsequent chunks as they finish, leaving only the final chunk's transfer exposed after prefill ends.

\noindent
\textbf{Predicting remaining prefill time.}
Under chunked prefill~\cite{agrawal2024taming}, per-step token counts vary with the active batch, token budget, and dynamic chunk cap, while attention cost grows with context length. Extrapolating from a fixed per-chunk duration therefore misestimates remaining prefill time $R_r$. Inspired by profiling-based latency modeling~\cite{agrawal2024vidur}, \alloc{} adopts a closed-form step model for the GPU execution duration of a prefill step with total tokens $T = \sum_i n_i$ and attention work $A$ as
\begin{equation}
\begin{aligned}
\hat{\tau}(T, A) &= \alpha_0 + \alpha_1 T + \alpha_2 A, \\
A &= \sum_i n_i\!\left(c_i + \frac{n_i}{2}\right),
\end{aligned}
\label{eq:step-model}
\end{equation}
where $n_i$ and $c_i$ are request $i$'s scheduled chunk size and already-computed context length. The three terms capture fixed launch overhead ($\alpha_0$), linear token compute ($\alpha_1 T$), and context-dependent attention ($\alpha_2 A$). Coefficients $(\alpha_0, \alpha_1, \alpha_2)$ are fitted online per model and parallelism layout from observed GPU step times via non-negative least squares (NNLS), with steps of at most 1,024 tokens fitted separately so trailing small chunks do not inherit an overestimated $\alpha_0$.

To obtain $R_r$, \alloc{} runs a \stReplay predictor on P. After each step, \stReplay simulates upcoming P scheduler iterations over the running and waiting queues under the token budget, concurrency limit, and dynamic chunk cap. For unscheduled requests, it estimates uncached tokens from recent prefix-hit ratios. This replay yields the workloads $(T_j, A_j)$ and predicted durations $\hat{\tau}_j = \hat{\tau}(T_j, A_j)$ for request $r$'s remaining $f_r$ future steps. To exclude host-side launch lag, P records the active step's GPU start time $t_{\mathrm{start}}$ with CUDA events and aligns it to the host clock via periodic side-stream reference events, giving projected finish time $\hat{e}_{\mathrm{cur}} = t_{\mathrm{start}} + \hat{\tau}_{\mathrm{cur}}$ and remaining time
\begin{equation}
R_r = \max(0,\, \hat{e}_{\mathrm{cur}} - t_{\mathrm{now}}) + \sum_{j=1}^{f_r}\bigl(\hat{\tau}_j + g\bigr),
\label{eq:remaining-time}
\end{equation}
where $t_{\mathrm{now}}$ is the current host time and $g$ is the observed inter-step scheduling gap. When $r$ is in its final chunk, $f_r = 0$ and Eq.~\ref{eq:remaining-time} reduces to the active step's remainder. During cold start before the latency model converges, P notifies on the final chunk. Refreshing $R_r$ every step narrows the prediction horizon, while unforeseen future arrivals lengthen actual prefill relative to $R_r$, giving \stReplay a slightly conservative bias toward early notification that avoids adding transfer latency to TTFT.

\noindent
\textbf{Lead-time calibration.}
P notifies D for request $r$ when $R_r \le L = \delta + X$, where $\delta$ is the control-path round-trip time and $X$ is the estimated KV transfer duration. Both terms are calibrated online. We measure $\delta$ from control-message round trips while excluding any time D spends waiting for free blocks. Otherwise, congestion on D would inflate $\delta$, cause P to notify even earlier, and worsen decode memory pressure. We estimate $X$ from the unwritten KV volume, P's queued write backlog, and measured per-rank write bandwidth, allowing lead time to adapt to transfer load.

\begin{table}[t]
\centering
\caption{\alloc{} prediction accuracy and the exposed transfer time.}
\label{tab:predict}
\vspace{2pt}
\small\setlength{\tabcolsep}{5pt}
\begin{tabular}{@{}lrrr@{}}
\toprule
Prompt length & 32K & 64K & 96K \\
\midrule
Ideal exposed transfer (ms) & 105 & 83 & 55 \\
\alloc{} exposed transfer (ms) & 119 & 95 & 62 \\
Gap to ideal (ms) & 14 & 12 & 7 \\
Exposed / TTFT (\%) & 2.98 & 0.95 & 0.35 \\
Gap / TTFT (\%) & 0.35 & 0.12 & 0.04 \\
\bottomrule
\end{tabular}
\end{table}

Tab.~\ref{tab:predict} evaluates \alloc{}'s prediction accuracy on cross-node HY3-A20B runs across 32K, 64K, and 96K prompts by comparing its exposed KV transfer time against ideal allocation timing. With ideal timing, KV produced at the end of prefill leaves an unavoidable exposed transfer. \alloc{} closely tracks this lower bound with 119, 95, and 62\,ms of exposed transfer, exceeding the ideal by only 14, 12, and 7\,ms. Relative to client TTFT, \alloc{}'s total exposed transfer is just 2.98\%, 0.95\%, and 0.35\%, and the prediction gap adds a negligible 0.35\%, 0.12\%, and 0.04\%.

\begin{figure}[t]
    \centering
    \includegraphics[width=1.0\linewidth]{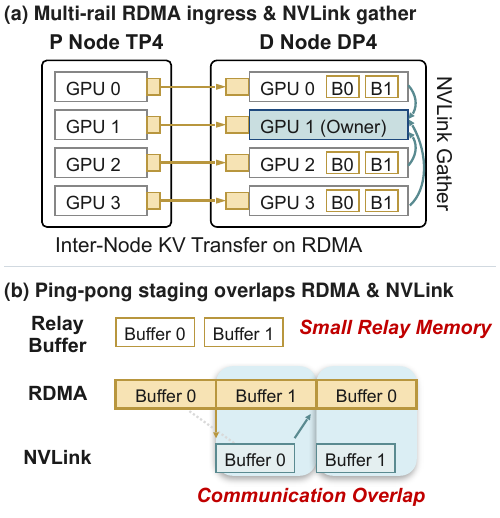}
    \vspace{-6mm}
    \caption{Multi-rail KV transfer and ping-pong staging in \xfer{}. (a) Incoming KV shards traverse $N$ parallel 1-to-1 RDMA rails before an intra-node NVLink gather to the owner GPU. (b) Two-slot ping-pong buffers overlap RDMA writes with NVLink gathers.}
    \label{fig:p2p}
\end{figure}

\subsection{\xfer{}: Multi-Rail KV Transfer}
\label{transfer}

Once \alloc{} cuts prefill-time occupancy, KV transfer duration dominates remaining pre-decode occupancy. Under asymmetric PD parallelism, such as $\mathrm{TP}=N$ on P and $\mathrm{DP}=N$ ($\mathrm{TP}=1$) on D, $N$-to-1 incast onto a single decode NIC throttles bandwidth and adds congestion backpressure~\cite{zhu2015congestion,li2019hpcc}. Unlike general multi-NIC relaying~\cite{ren2025enabling}, \xfer{} tailors multi-rail transfer to KV handoff, borrowing bounded ping-pong staging from peer KV pools to hide NVLink gathers behind RDMA.

\noindent
\textbf{Multi-rail RDMA transfer and NVLink gather.}
Fig.~\ref{fig:p2p}(a) illustrates \xfer{}'s data path. We call the decode GPU assigned to generate tokens for a request the \emph{owner}, and the peer decode GPUs assisting its transfer the \emph{relays}. Each relay pairs one-to-one with the same-rank GPU on the prefill instance. Instead of sending all $N$ prefill shards to the owner's single NIC, \xfer{} splits the $N$-to-1 transfer into $N$ parallel 1-to-1 RDMA writes across the decode node's NICs. One shard writes directly to the owner, while the remaining $N-1$ shards land on relays. The decode node then gathers the relayed shards into the owner's KV blocks over high-bandwidth intra-node NVLink. This decomposition balances sender and receiver NIC bandwidth and eliminates single-NIC incast. Without pipelining, however, staging entire shards on $N-1$ relays would occupy $(N-1)/N$ of the request's KV cache across the decode node, nearly doubling total decode-side HBM usage alongside the owner's destination blocks.

\noindent
\textbf{Ping-pong pipelining.}
To avoid large staging footprints and hide NVLink gather latency, \xfer{} pipelines each relay through two fixed-size staging buffer slots, as shown in Fig.~\ref{fig:p2p}(b). Each slot is sized just large enough to saturate per-rail RDMA bandwidth, at 16\,MiB on our H20 cluster as evaluated in Sec.~\ref{sec:scalability}. While RDMA writes chunk $k+1$ into buffer 1, NVLink concurrently gathers chunk $k$ from buffer 0 to the owner. Once buffer 1 completes, buffer 0 has already been drained and is reused for chunk $k+2$. Because NVLink gather latency per chunk is slightly shorter than per-rail RDMA write latency, the gather is hidden behind RDMA transfer, leaving only a small, bounded staging footprint of 32\,MiB per active relay rail.

\section{Implementation}
\label{imple}
\sys{} reclaims decode memory at three distinct stages of the handoff lifecycle. \sched{} acts \emph{before} allocation to mitigate head blocking with starvation protection. \alloc{} operates \emph{at} allocation time to reduce prefill-time occupancy while preserving compute-transfer overlap. \xfer{} works \emph{after} allocation to compress transfer duration under asymmetric parallelism. Because the three mechanisms target orthogonal intervals, they compose cleanly, leaving only the final chunk's transfer tail and minor prediction residuals unrecovered.

We implement \sys{} on top of vLLM development build \stPlain{0.18.1rc1.dev8250+ga3cee21d0} and NIXL~\cite{kwon2023vllm,nvidia_nixl}, adding approximately 14.7K lines of Python. All three mechanisms extend vLLM-Push via \texttt{NixlPushConnector}~\cite{vllmNixlPush}, overriding its scheduler and worker hooks without modifying model execution kernels. \sched{} runs inside the decode scheduler to decide which waiting requests receive free KV blocks. \alloc{} manages deferred allocation signals and streaming chunk writes between P and D. \xfer{} orchestrates multi-rail RDMA descriptors, on-demand relay borrowing, and NVLink gathers. AI coding agents assisted with implementation and debugging. The authors reviewed and validated all generated code.

\sys{} integrates with vLLM through four interfaces. In \stPlain{request}, the \stWaitAlloc state allows paired requests to wait on D without holding KV blocks. In \stPlain{scheduler}, the decode scheduler queries the connector upon arrival to defer block allocation, checks readiness notifications before allocating, and delegates allocation-failure handling to \sched{}. In \stPlain{base}, the connector adds hooks for deferred admission, allocation failures, and skipping blocked remote loads. Finally, in \stPlain{factory}, the module registers the connector so users can enable it via configuration without altering engine or worker loops.

\noindent
\textbf{\sched{} admission.}
When block allocation fails for a waiting request, the decode scheduler asks the connector whether the request may be skipped rather than terminating the admission round. If allowed, the scheduler continues scanning remaining candidates on the same DP rank in readiness order. To maintain bypass counters and protection state accurately, the connector tracks in-flight KV reservations, incremental KV growth during active decoding, and recent allocation failures.

\noindent
\textbf{\alloc{} deferred allocation and streaming writes.}
On arrival at D, a request enters \stWaitAlloc with zero blocks allocated, and the D worker sends pairing metadata to P via NIXL. At each prefill step, the P worker records the request's computed blocks, completed token count, and currently scheduled chunk size in connector metadata. The progress predictor consumes this metadata to estimate remaining prefill time and notifies D once the lead-time threshold is reached. D then allocates blocks through vLLM's existing KV block manager and returns their physical block IDs to P in a registration message, triggering asynchronous streaming writes.

\noindent
\textbf{\xfer{} multi-rail transfer and on-demand relaying.}
Routing metadata generated by the scheduler specifies the owner GPU, the assigned relay GPU for each prefill shard, and the corresponding KV slice from each P rank. Both P and D workers construct per-rail NIXL transfer descriptors directly from this metadata. For relay staging slots, \xfer{} borrows free blocks on demand from peer GPUs' existing KV pools on the same decode node and returns them immediately after each gather completes, requiring no separate GPU memory allocator.

\section{Evaluation}
\label{evaluation}

We structure our evaluation around six questions:
\begin{itemize}
    \setlength{\itemsep}{1pt}\setlength{\parskip}{0pt}\setlength{\parsep}{0pt}
    \item Does \sys{} improve throughput and reduce TTFT across different workloads? (Sec.~\ref{e2e})
    \item Does \sys{} increase the share of decode KV memory devoted to token generation? (Sec.~\ref{memory})
    \item How does reclaiming wasted KV capacity translate into higher decode concurrency? (Sec.~\ref{sec:attrib})
    \item How does \sys{} affect TTFT across short, medium, and long requests? (Sec.~\ref{ttft})
    \item How much does each optimization contribute to \sys{}'s gains over push and pull? (Sec.~\ref{sec:ablation})
    \item How do \xfer{}'s buffer size and depth affect transfer bandwidth, and why does \xfer{} save decode memory? (Sec.~\ref{sec:scalability})
\end{itemize}

\subsection{Experimental Setup}

\noindent
\textbf{Testbed.} Each server hosts eight NVIDIA H20 GPUs, each with 96\,GiB of HBM3 at 4.0\,TB/s and 148\,TFLOP/s of dense BF16 throughput, interconnected by 900\,GB/s bidirectional NVLink per GPU. For inter-node RDMA, each server has eight RoCE rails with two 200\,Gb/s ports each, yielding 50\,GB/s nominal line rate per direction.

\begin{table}[t]
  \centering
  \caption{Production and Weka agentic trace parameters.}
  \label{tab:eval-workloads}
  \small
  \begin{tabular}{@{}lrr@{}}
    \toprule
    \textbf{Parameter} & \textbf{Production} & \textbf{Weka~\cite{semianalysis_weka2026}} \\
    \midrule
    Sessions              & 1,183  & 393    \\
    Requests              & 21,192 & 98,827 \\
    Input $p_{10}$ (ktok) & 46.3   & 32.7   \\
    Median input (ktok)   & 98.6   & 142.0  \\
    Input $p_{90}$ (ktok) & 169.4  & 549.5  \\
    \bottomrule
  \end{tabular}
\end{table}

\begin{table}[t]
  \centering
  \caption{Disaggregated prefill and decode deployments by model and trace.}
  \label{tab:eval-models}
  \small
  \setlength{\tabcolsep}{2pt}
  \begin{tabularx}{\columnwidth}{@{}>{\raggedright\arraybackslash}Xcccc@{}}
    \toprule
    \multirow{2}{=}{\centering\textbf{Model}}
      & \multicolumn{2}{c}{\textbf{Production}}
      & \multicolumn{2}{c}{\textbf{Weka}} \\
    \cmidrule(lr){2-3}\cmidrule(l){4-5}
    & \textbf{Prefill } & \textbf{Decode }
      & \textbf{Prefill } & \textbf{Decode } \\
    \midrule
    Qwen3-30B-A3B   & DP4$\times$TP4 & DP4 & DP2$\times$TP4 & DP2 \\
    \addlinespace
    Qwen3-235B-A22B & DP4$\times$TP4 & DP8 & DP4$\times$TP4 & DP8 \\
    \addlinespace
    HY3-A20B        & DP2$\times$TP8 & DP8 & DP3$\times$TP8 & DP8 \\
    \addlinespace
    MiniMax-M2.7    & DP2$\times$TP8 & DP8 & DP2$\times$TP8 & DP8 \\
    \bottomrule
  \end{tabularx}
\end{table}

\begin{figure*}[t]
    \centering
    \includegraphics[width=1\linewidth]{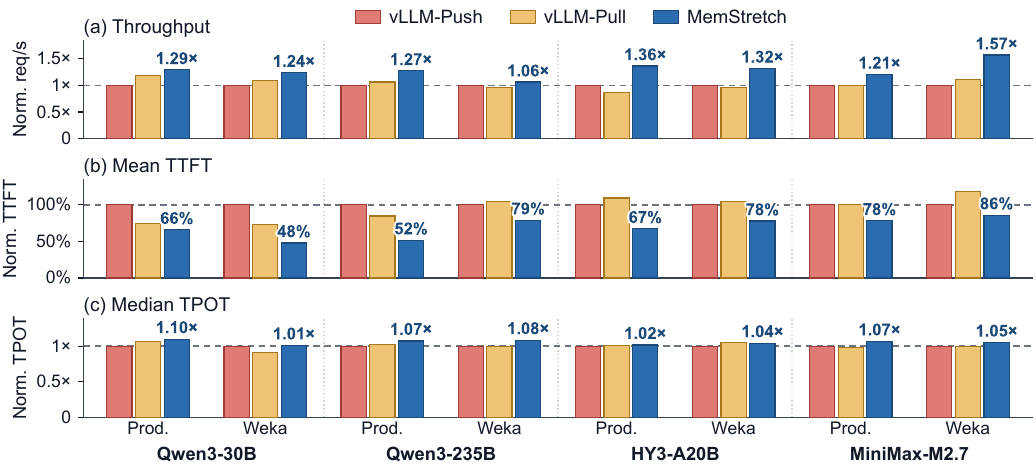}
    \vspace{-2mm}
    \caption{End-to-end request throughput, mean TTFT, and median TPOT across four models and two agentic traces, normalized to vLLM-Push.}
    \label{fig:e2e}
\end{figure*}

\noindent
\textbf{Workloads and Metrics.} We evaluate on two multi-turn agentic traces summarized in Tab.~\ref{tab:eval-workloads}: a production trace derived from the request-length distribution of an internal multi-turn coding agent, and SemiAnalysis's public Weka Claude Code agent trace~\cite{semianalysis_weka2026}. When a trace's maximum request length exceeds a model's context limit or per-rank KV cache capacity, we uniformly scale all request lengths in the trace to satisfy the constraint while preserving the relative distribution of short and long requests. To measure active decode KV capacity, we track active requests and their block occupancy continuously from the first generated token to completion.

\noindent
\textbf{Models and Deployment.} Tab.~\ref{tab:eval-models} lists the four evaluated models, Qwen3-30B-A3B and Qwen3-235B-A22B~\cite{yang2025qwen3}, HY3-A20B~\cite{tencent2026hy3}, and MiniMax-M2.7~\cite{minimax2026m2}, along with their disaggregated parallelism layouts. Together they span compact to large-scale parameter footprints, with per-rank decode KV capacities ranging from roughly 126K tokens on HY3-A20B to over 700K tokens on Qwen3-30B-A3B. For each deployment in Tab.~\ref{tab:eval-models}, prefill TP width and decode node size are chosen so model weights and long-context KV pools fit in HBM without starving decode concurrency. On decode instances, all models run data-parallel attention together with expert parallelism (EP) for the MoE layers. Prefill instances enable prefix caching and chunked prefill~\cite{agrawal2024taming}, and decode instances set a 6\% allocation watermark.

\noindent
\textbf{Baselines.} We implement \sys{} on vLLM and NIXL~\cite{kwon2023vllm,nvidia_nixl}. To isolate KV handoff effects from framework-level scheduling or kernel differences, we compare against two connectors inside the same vLLM and NIXL stack. \textbf{vLLM-Push}, backed by \texttt{NixlPushConnector}~\cite{vllmNixlPush}, allocates decode blocks upon admission and issues sender-initiated RDMA writes from P, mirroring push-based systems such as Mooncake~\cite{mooncake}. \textbf{vLLM-Pull}, backed by \texttt{NixlPullConnector}~\cite{vllmNixlPull}, waits until prefill completes before allocating decode blocks and issuing receiver-initiated RDMA reads, representing pull-based designs such as KVDirect~\cite{chen2024kvdirect}.

\subsection{End-to-End Results}
\label{e2e}
\noindent
\textbf{Throughput.} Fig.~\ref{fig:e2e}(a) compares request completion throughput across all eight model-trace workloads. \sys{} outperforms both baselines on every workload. Compared with vLLM-Push, \sys{} improves throughput by 29.2\% on average and up to 57\%. Compared with vLLM-Pull, the average gain is 26.3\% and the maximum is 57.8\%. By deferring block commitment with \alloc{}, backfilling past blocked queue heads with \sched{}, and accelerating asymmetric transfers with \xfer{}, \sys{} converts previously wasted HBM into larger concurrent decode batches.

\noindent
\textbf{TTFT.} Fig.~\ref{fig:e2e}(b) shows that \sys{} achieves the lowest mean TTFT on every workload. Compared with vLLM-Push, \sys{} reduces mean TTFT by 30.8\% on average and up to 52.1\%. Compared with vLLM-Pull, \sys{} reduces mean TTFT by 28.0\% on average and up to 39.1\%. Notably, on four of the eight workloads (Qwen3-235B Weka, HY3-A20B Production and Weka, and MiniMax-M2.7 Weka), vLLM-Pull exhibits higher TTFT than vLLM-Push, because allocating after prefill places KV transfer on the critical path and keeps source KV pinned on P longer. \sys{} avoids this trade-off by overlapping KV writes with late prefill while still freeing decode capacity sooner.

\noindent
\textbf{Variation Across Models.} Gains vary with per-rank decode KV pressure and request-size skew. Workloads with tight per-rank KV capacity and long agentic turns suffer severe head blocking and pre-decode contention under both baselines, giving \sys{} the largest headroom. Relative to vLLM-Push, \sys{} achieves 1.57$\times$ throughput on MiniMax-M2.7 Weka and 1.36$\times$ and 1.32$\times$ on HY3-A20B Production and Weka, where each decode rank holds roughly 126K tokens.

\noindent
\textbf{TPOT.} Fig.~\ref{fig:e2e}(c) shows that despite higher decode concurrency, \sys{} keeps median TPOT nearly unchanged, averaging 59.7\,ms versus 56.5\,ms for vLLM-Push, a 5.5\% increase.

\begin{figure*}[t]
    \centering
    \begin{minipage}[t]{0.318\textwidth}
        \centering
        \vbox to 2.15in{\vfil\hbox to \linewidth{\hfil\includegraphics[width=\linewidth,height=2.12in,keepaspectratio]{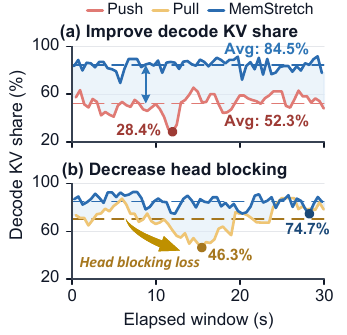}\hfil}}
        \vspace{-2mm}
        \caption{\sys{} (a) improves decode KV share over vLLM-Push and (b) reduces head blocking drops compared with vLLM-Pull.}
        \label{fig:e6}
    \end{minipage}\hfill
    \begin{minipage}[t]{0.318\textwidth}
        \centering
        \vbox to 2.15in{\vfil\hbox to \linewidth{\hfil\includegraphics[width=\linewidth,height=2.12in,keepaspectratio]{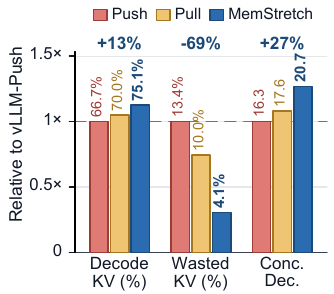}\hfil}}
        \vspace{-2mm}
        \caption{Decode KV share, wasted KV share, and concurrent decode requests averaged across all workloads normalized to vLLM-Push.}
        \label{fig:e7}
    \end{minipage}\hfill
    \begin{minipage}[t]{0.318\textwidth}
        \centering
        \vbox to 2.15in{\vfil\hbox to \linewidth{\hfil\includegraphics[width=\linewidth,height=2.12in,keepaspectratio]{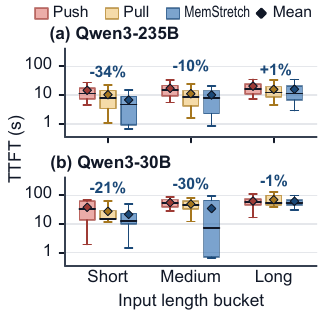}\hfil}}
        \vspace{-2mm}
        \caption{Matched-request TTFT distribution by input length. Labels show \sys{} vs. the faster baseline.}
        \label{fig:e8}
    \end{minipage}
    \vspace{-2mm}
\end{figure*}

\subsection{Decode Memory Utilization}
\label{memory}

Fig.~\ref{fig:e6} traces the active decode KV share over 30\,s congested windows on Qwen3-30B-A3B Production, showing that vLLM-Push and vLLM-Pull leave decode capacity underutilized for different reasons. In Fig.~\ref{fig:e6}(a), heavy early reservations under vLLM-Push tie up blocks during prefill queuing and computation, depressing the active decode share to 52.3\% in this window and as low as 28.4\%. In contrast, \sys{} holds waiting requests in \stWaitAlloc{} until late in prefill, sustaining an average active share of 84.5\% with far smaller variance. In Fig.~\ref{fig:e6}(b), although vLLM-Pull eliminates early allocation, strict FIFO admission still causes sawtooth utilization drops whenever a large request stalls at the queue head. In this window, vLLM-Pull's active decode share averages 70.5\% and plunges to 46.3\% before recovering, because strict FIFO prevents smaller queued requests from using blocks released by finishing decodes. By admitting ready requests that fit through \sched{}, \sys{} smooths out these oscillations.

\insight{Deferring allocation in \alloc{} saves decode memory over push. \sched{} smooths the decode memory utilization oscillations.}

\subsection{Reclaimed KV Capacity Drives Higher Concurrency}
\label{sec:attrib}
Fig.~\ref{fig:e7} reports decode KV share, wasted KV share, and decode concurrency, averaged with equal weight across the workloads in Fig.~\ref{fig:e2e}. Under vLLM-Push, decoding occupies 66.7\% of the KV pool on average, while 13.4\% is wasted in pre-decode occupancy or head-blocked free capacity. Each deployment decodes an average of 16.3 requests concurrently. By deferring allocation, vLLM-Pull reduces the wasted share by 25\% relative to vLLM-Push, to 10.0\%, raising the active decode share only modestly, to 70.0\%, and concurrency to 17.6 requests. However, it does not address head blocking or transfer stalls on the critical path.

By coordinating \sched{}, \alloc{}, and \xfer{}, \sys{} cuts average wasted KV share to 4.1\%, 69\% lower than vLLM-Push and 59\% lower than vLLM-Pull, while raising active decode KV share to 75.1\%. This recovered capacity expands average concurrent decode requests to 20.7, a 27\% increase over vLLM-Push and an 18\% increase over vLLM-Pull. Because decode throughput is bounded by memory bandwidth and rises with batch size, this higher concurrency accounts for \sys{}'s average end-to-end throughput gains of 29.2\% over vLLM-Push and 26.3\% over vLLM-Pull.

\subsection{TTFT Across Input Lengths}
\label{ttft}
Fig.~\ref{fig:e8} shows matched-request TTFT distributions across short, medium, and long input buckets on two workloads, partitioned by scaled request lengths: Qwen3-235B-A22B Production at $<53$K, 53K to 89K, and $\ge89$K tokens, and Qwen3-30B-A3B Weka at $<33$K, 33K to 114K, and $\ge114$K tokens. Each label reports \sys{}'s mean TTFT change relative to the faster baseline in that bucket.

\sched{} allows short and medium requests to bypass blocked queue heads when they fit in free memory, sharply reducing their wait times. As Fig.~\ref{fig:e8}(a) shows, \sys{} reduces mean TTFT by 34\% on short prompts compared with the faster baseline vLLM-Pull. On medium prompts, it reduces mean TTFT by 10\% over vLLM-Pull. Fig.~\ref{fig:e8}(b) shows that \sys{} lowers mean TTFT by 21\% on short prompts and 30\% on medium prompts over vLLM-Pull, and by 43\% and 38\% over vLLM-Push.

Equally important, \sched{}'s bypass limit prevents backfilling from starving long requests. On Qwen3-30B-A3B Weka, \sys{} achieves a long-prompt mean TTFT of 61.1\,s, which is 1\% lower than vLLM-Push and 12\% lower than vLLM-Pull. On Qwen3-235B-A22B Production, its long-prompt mean TTFT is 16.0\,s, 22\% lower than vLLM-Push and 1\% higher than vLLM-Pull. Its median TTFT is also lower at 11.3\,s, compared with 12.2\,s for vLLM-Pull and 16.4\,s for vLLM-Push. The reclaimed decode KV capacity raises batch concurrency and throughput, freeing KV blocks faster. Together with overlapped KV writes, this faster turnover offsets the brief delay when shorter requests bypass a large prompt.

\insight{\sched{} makes short prompts proceed while a long request waits for enough KV blocks. Long requests still achieve comparable TTFT because higher decode throughput frees blocks sooner, more than offsetting the delay from being bypassed.}

\subsection{Ablation Study}
\label{sec:ablation}

\begin{figure}[t]
    \centering
    \includegraphics[width=1\linewidth]{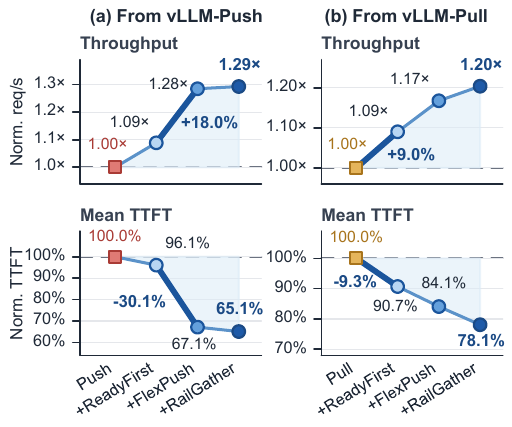}
    \vspace{-3mm}
    \caption{Ablation study progressively adding \sched{}, \alloc{}, and \xfer{} starting from (a) vLLM-Push on Qwen3-30B-A3B and (b) vLLM-Pull on MiniMax-M2.7.}
    \label{fig:ablation}
\end{figure}

To isolate how each component of \sys{} contributes to its end-to-end improvements, Fig.~\ref{fig:ablation} progressively enables \sched{}, \alloc{}, and \xfer{} on Production traces, starting from vLLM-Push on Qwen3-30B-A3B in (a) and vLLM-Pull on MiniMax-M2.7 in (b). Each percentage below is relative to the preceding configuration.

\noindent\textbf{From vLLM-Push.} Under vLLM-Push, decode capacity is lost to head blocking and early reservation throughout prefill. Enabling \sched{} allows requests that fit to backfill past blocked heads, raising throughput to 1.09$\times$ and lowering mean TTFT to 96.1\%. \alloc{} provides the largest gain by deferring block commitment until late in prefill while overlapping KV writes, raising throughput by 18.0\% to 1.28$\times$ and lowering mean TTFT by 30.1\% to 67.1\%. Finally, \xfer{} parallelizes KV delivery across RDMA rails, bringing throughput to 1.29$\times$ and mean TTFT to 65.1\%. Its incremental gain is modest on this compact 4-to-1 workload because per-request KV volume is small and \alloc{} already overlaps most transfers with prefill. Overall, \sys{} improves throughput by 29.3\% and reduces mean TTFT by 34.9\% over vLLM-Push.

\noindent\textbf{From vLLM-Pull.} Because vLLM-Pull allocates only after prefill, its remaining waste is dominated by FIFO head blocking. \sched{} drives the largest single gain, raising throughput by 9.0\% to 1.09$\times$ and cutting mean TTFT by 9.3\% to 90.7\%. Adding \alloc{} overlaps KV writes with late prefill, raising throughput by 7.1\% to 1.17$\times$ and lowering mean TTFT by 7.3\% to 84.1\%. Enabling \xfer{} on this 8-to-1 deployment adds 3.1\% throughput to 1.20$\times$ and cuts mean TTFT by 7.1\% to 78.1\%, for overall gains of 20.4\% and 21.9\%.

\insight{Relative to vLLM-Push, \alloc{} drives the largest gains by cutting early-allocation occupancy. Compared with vLLM-Pull, \sched{} leads by reducing head blocking, with \alloc{} and \xfer{} adding substantial further gains.}

\subsection{Sensitivity Study of \xfer{}}
\label{sec:scalability}

\begin{figure}[t]
    \centering
    \includegraphics[width=1\linewidth]{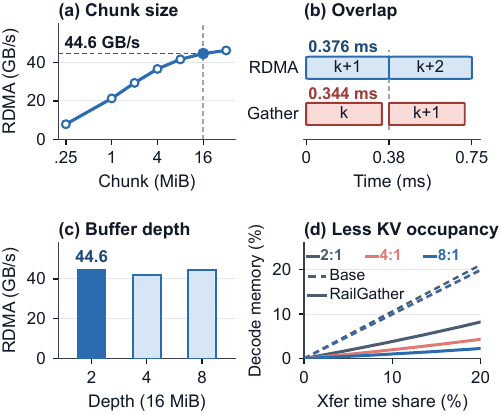}
    \vspace{-3mm}
    \caption{\xfer{} parameter selection and transfer memory-time model: (a) chunk size sweep, (b) RDMA vs. NVLink gather timing at 16\,MiB, (c) ping-pong depth sweep, and (d) \xfer{} decreases KV occupancy.}
    \label{fig:designp2p}
\end{figure}

Fig.~\ref{fig:designp2p} evaluates \xfer{} on an 8-rail H20 cluster, covering its sensitivity to chunk size and ping-pong buffer depth, the overlap between RDMA and NVLink transfers, and the trade-off between relay buffer overhead and transfer latency. Fig.~\ref{fig:designp2p}(a) sweeps chunk size over eight concurrent 1-to-1 RDMA paths. Per-rail bandwidth already saturates at 16\,MiB, reaching 44.6\,GB/s, 96.5\% of the 46.2\,GB/s peak at 32\,MiB. Larger chunks expand relay memory with negligible throughput gain. Fig.~\ref{fig:designp2p}(b) confirms full pipeline overlap at 16\,MiB. Intra-node NVLink gather completes in 0.344\,ms, fitting within the 0.376\,ms per-chunk RDMA write slot so aggregation hides behind inter-node transfer. Fig.~\ref{fig:designp2p}(c) sweeps buffer depth at 16\,MiB and shows that depth 2 suffices to saturate RDMA bandwidth at 44.6\,GB/s. Depths of 4 and 8 merely consume extra staging memory. Together, the default 16\,MiB at depth 2 configuration caps staging memory at 32\,MiB per active relay rail.

Fig.~\ref{fig:designp2p}(d) shows how KV transfer memory occupancy and transfer time vary across prefill TP and decode DP configurations, with the x-axis indicating the share of inference time spent on KV transfer. Consider a request whose KV cache is 6.07\,GiB (a 34K-token prompt on Qwen3-235B-A22B). Even after accounting for borrowed relay buffers, \xfer{} substantially lowers decode-node memory occupancy. Each relay GPU holds only 32\,MiB per request, adding just 0.5\% to the 6.07\,GiB KV cache. Meanwhile, parallel multi-rail transfer cuts KV transfer time by 66.6\% at 2-to-1, 82.0\% at 4-to-1, and 91.1\% at 8-to-1, as single-NIC incast cuts baseline bandwidth by 36\% to 41\% from 50\,GB/s. Because this latency reduction far outweighs the small relay overhead, \xfer{} reduces decode-node transfer memory occupancy by 63.9\% at 2-to-1, 80.1\% at 4-to-1, and 89.8\% at 8-to-1 when transfer accounts for 10\% of serving time.

\insight{Though requiring relay memory, \xfer{} still saves decode memory due to lower KV transfer time.}
\section{Related Work}
\label{related}

\noindent
\textbf{PD Disaggregation and KV Handoff.}
Prior work on disaggregated LLM serving follows two main directions. The first tailors resource provisioning to the distinct compute and memory-bandwidth demands of prefill and decode. DistServe and TetriInfer select phase-specific parallelism and scheduling strategies to meet latency SLOs~\cite{distserve,hu2024tetriinfer}, and Splitwise runs each phase on a different hardware type~\cite{splitwise}. At the cluster level, MemServe manages a shared elastic context pool~\cite{hu2024memserve}, while P/D-Serve and Arrow dynamically adapt PD ratios and instance scaling online~\cite{jin2024pdserve,wu2025arrow}. MegaScale-Infer further disaggregates attention from MoE experts~\cite{zhu2025megascale}.

Some work focuses on cross-instance KV cache transfer. KVDirect adopts pull-based transfer, in which D initiates the read after prefill completes~\cite{chen2024kvdirect}, and D\'ej\`aVu streams KV caches between prompt and token stages for pipeline-parallel serving~\cite{strati2024d}. FlowKV packs KV blocks into contiguous layouts and applies load-aware cluster scheduling~\cite{li2025flowkv}, while LMCache and CacheGen optimize KV caching and streaming~\cite{liu2025lmcache,liu2024cachegen}. BlueConnect, Blink, and TACCL optimize collectives over heterogeneous topologies~\cite{cho2019blueconnect,wang2020blink,shah2023taccl}, FuseLink relays traffic via peer GPUs to use idle NICs~\cite{ren2025enabling}, and TENT sprays transfer slices across multi-rail links~\cite{ren2026tent}. Unlike prior work, which optimizes either phase provisioning or a single transfer stage, \sys{} reduces decode-side KV capacity waste. It does so by coordinating readiness-aware admission (\sched{}), progress-driven allocation (\alloc{}), and pipelined multi-rail transfer (\xfer{}).

\noindent\textbf{KV Cache Management and Request Scheduling.} 
Prior work also explores KV cache management and request scheduling. PagedAttention in vLLM and vAttention nearly eliminate KV fragmentation~\cite{kwon2023vllm,prabhu2025vattention}, and SGLang reuses the KV caches of shared prefixes across requests~\cite{zheng2024sglang}. KIVI and KVQuant quantize KV tensors~\cite{liu2024kivi,hooper2024kvquant}, while eviction and sparse-attention methods prune low-importance tokens~\cite{zhang2023h2o,liu2023scissorhands,xiao2024streamingllm,tang2024quest,wu2026crosskv,wang2025mcbp,wang2026pade}. Offloading systems move KV caches to host DRAM or SSDs to expand capacity or reuse prefixes~\cite{sheng2023flexgen,lee2024infinigen,mooncake,gao2024cachedattention,yu2025pensieve}. On the scheduling side, Orca and Sarathi-Serve use continuous batching and chunked prefill to avoid stalling ongoing decodes~\cite{yu2022orca,agrawal2024taming}, while elastic serving systems adapt parallelism and placement across GPUs~\cite{wu2024loongserve,li2023alpaserve,miao2024spotserve}. FastServe, Llumnix, and Autellix apply preemptive scheduling, live migration, and program-aware prioritization~\cite{wu2023fast,sun2024llumnix,luo2025autellix}. \sys{} neither alters KV representations nor offloads active decode caches, so it is orthogonal to these compression and offloading techniques. Unlike these schedulers, which order or migrate requests already holding KV memory, \sched{} governs when a request claims decode-side KV memory based on prefill and transfer readiness, making it composable with them.

\section{Conclusion}

In prefill-decode disaggregated LLM serving, decode KV memory bounds concurrency and throughput, yet substantial capacity is lost during PD handoff to FIFO head blocking, early block reservation, and KV transfer incast. We presented \sys{}, a vLLM-based system that reclaims this capacity by coordinating readiness-aware admission (\sched{}), progress-driven allocation (\alloc{}), and pipelined multi-rail transfer (\xfer{}). Across all workloads, \sys{} cuts wasted KV share by 69\% and 59\%, improves throughput by 29.2\% and 26.3\%, and lowers mean TTFT by 30.8\% and 28.0\% over vLLM-Push and vLLM-Pull, respectively, with median TPOT nearly unchanged.

\bibliographystyle{plain}
\bibliography{refs}

\end{document}